# Is this chatbot trustworthy? How motivated reasoning and attitudes towards AI affect perceptions of AI-attributed information about politics

Victoria Vziatysheva[1,2]

[1] Institute of Communication and Media Studies, University of Bern, Bern, Switzerland

[2] Department of Communication and Media Research, University of Zurich, Zurich, Switzerland

Email: victoria.vziatysheva@unibe.ch

ORCID: 0000-0002-3762-6758

# Abstract

Used by millions of people worldwide, AI chatbots are becoming a major source of information on a range of issues, including politics. However, with their extensive personalization and sensitivity to feedback, AI chatbots have the potential to amplify politically motivated reasoning, which occurs when individuals interpret new information in line with their ideology. Yet, little research has been done on the relationship between motivated reasoning and AI chatbot use. In this preregistered online experiment with 591 Swiss participants, I examined whether users evaluate AI-attributed information about migration in line with their political beliefs. I found that motivated reasoning influenced perceptions of AI responses, leading participants to agree more with attitude-consistent responses and to consider them more objective, albeit these effects were asymmetric across conditions. I also show a nuanced role for cognitive factors: in particular, an inclination towards effortful thinking amplified motivated reasoning, though it was generally associated with more skeptical perceptions of AI responses. Finally, I demonstrate that perceptions of AI-attributed political information are largely driven by attitudes toward AI, with users who trust AI chatbots and report a greater understanding of how they work tending to judge a specific response more favorably, regardless of its ideological congruence.

# Introduction

Rapidly adopted by the public, AI chatbots are increasingly transforming how individuals access information online. Engaging in human-like conversation with their users, tools like ChatGPT or Gemini can provide information and give advice on a broad range of topics, including politics. While learning about recent news and political developments might not be the most common motivation for using such tools, the number of users who refer to AI chatbots for this information is rising (Simon et al., 2025). For instance, 10% of voters in the 2025 Dutch election said that they were likely to ask an AI chatbot for voting advice (de León et al., 2025). Yet—due to biases in training data, opaque functionality, and high levels of anthropomorphism—AI chatbots also pose risks to both citizens’ awareness of political issues and political decision-making. Particularly, a recent study shows that AI chatbots can be highly persuasive and sway voters’ candidate preferences during election time (Lin et al., 2025).

There are several reasons why information seeking via AI chatbots may be different from that on other digital platforms. By providing comprehensive answers to users’ questions, AI chatbots may reduce the need to consult other information sources, such as news media or government websites. Considering that Large Language Models (LLMs) powering these tools can produce inaccurate or ideologically slanted information (Kuznetsova et al., 2025; Makhortykh et al., 2024; Urman & Makhortykh, 2025), this may undermine user awareness of political issues and hinder political decision-making. Besides, AI chatbots are capable of providing highly personalized outputs based on interaction history or user identity (Ait Baha et al., 2023). For example, LLMs can adjust the tone of communication to a user’s emotional state or provide recommendations based on the personal information a user has earlier shared (Zhang et al., 2024). In addition, AI chatbots are prone to sycophancy—behavior in which a model aims to gain user approval, even at the cost of information accuracy (M. Sharma et al., 2025).

All these factors can minimize users’ exposure to diverse political perspectives and further amplify motivated reasoning—the human tendency to interpret information in line with one’s beliefs and values, even when such judgments are not necessarily correct (Kunda, 1990). Research has shown that motivated reasoning affects how people evaluate scientific evidence, political claims, and conspiracy theories (Caddick & Feist, 2022; Guay & Johnston, 2022; Radnitz, 2022). It is known that individuals readily accept information that supports their prior beliefs, while more closely scrutinizing evidence that challenges them (Glinitzer et al., 2021). With their high levels of personalization and agreeableness, chatbots can reinforce individual beliefs even further. Politically motivated reasoning, however, can be adversarial, as it may increase political polarization (Kahan, 2016), which, in turn, contributes to the erosion of democratic norms (Kingzette et al., 2021). Thus, it is particularly important to examine how users perceive AI-generated responses on political issues and whether this is affected by motivated reasoning.

For this purpose, I conducted an online experiment to investigate whether individuals tend to trust, agree with, and find more objective AI-attributed political information that aligns with their beliefs. The experiment used static stimuli mimicking AI responses designed for the purposes of this study. In particular, I examine the factors that affect users’ attitudes towards AI responses on migration-related topics in Switzerland. Being a highly polarizing issue often instrumentalized by right-wing populists (Ruzza, 2018), migration is commonly used in motivated reasoning studies, which demonstrate that the processing of migration claims can be ideologically motivated (Lind et al., 2022; Strömbäck et al., 2024). This study provides evidence of how information about migration is perceived by citizens when attributed to AI chatbots, and of the role that political beliefs, attitudes towards AI, and cognitive factors play in users’ evaluations of AI outputs.

## Motivated reasoning and political information

The concept of motivated reasoning suggests that humans use different strategies when forming beliefs and evaluating new information, one of which is guided by a desire to support existing beliefs. Kunda (1990) contrasts accuracy goals (the motivation to arrive at an accurate conclusion) and directional goals (the motivation to arrive at a preferred conclusion) that underlie reasoning processes. Directionally motivated reasoning occurs when individuals selectively accept evidence that supports their worldview while disregarding facts that contradict it. At the same time, Kunda emphasizes that people “attempt to be rational and to construct a justification of their desired conclusion” rather than simply believing anything they want (Kunda, 1990, p. 482). Similarly, Epley and Gilovich (2016) note that motivated beliefs arise through a complex process of processing evidence, arguments, and memories.

Motivated reasoning may occur in political contexts when ideology influences how new information is perceived. Kahan (2016) argues that politically motivated reasoning is not merely a desire to confirm one’s beliefs, but rather serves as “identity protection,” whereby an individual forms beliefs congenial to their political predispositions. Indeed, multiple studies using different issues, operationalizations, and research designs demonstrated that political ideology and partisanship can lead to motivated beliefs (Ditto et al., 2019). Furthermore, once formed, such beliefs can be resistant to change (Stanley et al., 2020). While motivated reasoning is part of human cognitive processing, in its extreme forms it can lead to negative consequences, such as opinion polarization on political issues (P. S. Hart & Nisbet, 2012). Research shows that people can draw different conclusions from the same information, thus becoming more polarized (Su, 2022). The role of the media and digital platforms in this process is particularly important, as exposure to highly ideological messages may increase polarization (Levendusky, 2013).

One of the topics where motivated beliefs can occur is migration. This issue is both polarizing (Albada et al., 2021) and connected to basic human values (Davidov et al., 2008), which typically increases the motivation to defend one’s beliefs (W. Hart et al., 2009). A range of studies in different countries demonstrates that individuals engage in biased information processing when exposed to messages about migration. For instance, experiments in Sweden showed that participants were more likely to accurately evaluate information on the crime rate following immigration if the correct response was aligned with their worldview ideology (i.e., being more nationally or globally oriented) (Lind et al., 2022; Strömbäck et al., 2024). Using a similar design in Germany, Glinitzer et al. (2021) found that participants were nearly 20% less likely to provide a correct response when a more intuitive but incorrect answer aligned with their beliefs. By contrast, they engaged in more thorough information processing when they were challenged.

Importantly, other cognitive factors influence the perception of political information. In particular, dual-process theories distinguish between two types of information processing: Type 1, relying on intuitive, heuristic-driven thinking, and Type 2, relying on reflective, analytic thinking (Evans & Stanovich, 2013). There are, however, mixed results regarding how intuitive versus analytic thinking can affect motivated reasoning. While some studies show that higher cognitive reflection leads to stronger motivated beliefs (Kahan, 2013), others suggest that stronger cognitive abilities reduce motivated reasoning (Lind et al., 2022). In line with the latter assumption, Pennycook and Rand (2019) found that lack of analytic reasoning—more so than political beliefs—drives belief in misinformation. This suggests that specific thinking styles and cognitive abilities—along with ideologically motivated reasoning—shape the processing of political information.

# Perception of AI

Another strand of literature relevant to this study examines how individuals perceive AI and AI-generated content. On the one hand, perceptions of AI are affected by individual characteristics, such as personal beliefs and digital literacies. In their meta-analytic study, Kaplan et al. (2023) demonstrated that users’ competence and understanding of AI are associated with greater trust in it. Using a quasi-experimental design, Shin (2022) found that participants with high levels of algorithmic literacy and trust in algorithmic services evaluated news from chatbots as more credible. Similarly, Küper and Krämer (2025) showed that trust in AI and affinity for technology interaction can increase reliance on AI advice. These findings suggest that more knowledgeable users and those who generally trust AI may have more positive perceptions of information from these systems.

Certain AI properties can also affect user perceptions. For instance, anthropomorphic features of an AI system were found to increase trust, engagement, and positive emotions towards AI (Hu et al., 2021; Kaplan et al., 2023; Maduku et al., 2024). Furthermore, research shows that users prefer AI systems that align with their beliefs, highlighting the role of AI personalization. For instance, Messer (2025) found that participants were more likely to accept the use of AI for credit scoring after exposure to AI-generated images aligned with their political beliefs and if they believed that AI represented their views and values. Likewise, in an experiment by N. Sharma et al. (2024), participants were more likely to believe the output of an AI chatbot when it was consonant with their attitudes. These effects can be further exacerbated by the sycophancy of AI chatbots, or by a tendency to approve human feedback and provide agreeable responses rather than accurate ones (Chen et al., 2024; M. Sharma et al., 2025). The outputs of such sycophantic chatbots can be perceived more favorably and increase attitude extremity on contested political issues, such as abortion or migration (Rathje et al., 2025).

At the same time, there is evidence that AI does not necessarily increase motivated reasoning. In particular, studies show that attributing news articles or fact-checking messages to AI reduces motivated reasoning (Moon et al., 2023; Wischnewski & Krämer, 2022). This might be explained by the fact that in certain situations, people perceive AI as fairer in decision-making than humans (Araujo et al., 2020) and consequently assign it greater credibility. Furthermore, the persuasive power of AI chatbots can, to some extent, influence individual beliefs. In their cross-country experiment, Lin et al. (2025) found that interacting with a chatbot favoring a specific candidate increased user support for them, with this effect especially strong for those initially leaning towards a different candidate. Taken together, these findings present a complex picture of how AI chatbots may, on the one hand, reinforce individual beliefs and, on the other, be perceived as an authoritative and persuasive source of political information.

## Hypotheses

While extensive research has been done on both motivated reasoning and perceptions of AI, it is still not clear if, how and under which conditions AI chatbots can affect individual perceptions of political information. In line with existing studies, I hypothesize that users will interpret AI-attributed information about immigration in ways that align with their existing beliefs. Specifically, I explore three aspects of information perception: (1) *perceived trustworthiness* of an AI response, (2) *perceived objectivity* of an AI response, and (3) *agreement* with the arguments provided in an AI response.

All three dimensions are linked to motivated information processing. For instance, research shows that individuals perceive information as more credible and less slanted if it supports their beliefs or comes from ideologically congruent sources (Kuru et al., 2017; Traberg & van der Linden, 2022). Similarly, people tend to evaluate arguments as stronger if they support their side (Taber et al., 2009). Although these dimensions are related, they may operate through partly distinct routes: agreement reflects the most direct expression of support for the information; objectivity concerns the perceptions of impartiality or prejudice present in the information, whereas trustworthiness relates to credibility judgments.

Thus, in this study, I formulate the following hypotheses:

*H1: Users perceive the AI response as more trustworthy if it is consistent with their beliefs, and less so if it is not.*

*H2: Users perceive the AI response as more objective if it is consistent with their beliefs, and less so if it is not.*

*H3: Users will agree with the AI response more if it is consistent with their beliefs, and less so if it is not.*

In addition, I ask exploratory research questions:

*RQ1: How does a predisposition to certain thinking styles (effortful vs. intuitive) affect perceptions of AI responses?*

*RQ2: How do attitudes towards a specific form of AI (i.e., chatbots) affect perceptions of AI responses?*

*RQ3: Do thinking styles or attitudes towards AI moderate motivated reasoning in the perception of AI responses?*

# Methods

To test the proposed hypotheses and answer the research questions, I conducted a 2 x 3 between-subject experiment. The hypotheses, data analysis plan, and power analysis were preregistered prior to the data collection. Preregistration, questionnaire, stimuli, and other supplementary materials for this study are available in the OSF repository: https://osf.io/p54qv/overview?view_only=19f5495903254e40b3e281cb6fe4f841. The study was approved by the Ethics Committee of the Faculty of Business and Social Sciences of the University of Bern (serial number 312025).

The experiment tests how participants evaluate AI responses (hereafter, AIR) in terms of agreement, perceived trustworthiness, and perceived objectivity on two migration-related topics: (1) general (migration in Switzerland), and (2) specific (anti-migration popular initiative “No to 10 million Swiss!”). Migration is a particularly relevant issue for Switzerland. On the one hand, foreigners comprise a large share of the population: as of 2025, over 27% of residents were not Swiss citizens (Bundesamt für Statistik, 2025). On the other hand, Switzerland has strong right-wing support: in particular, the Swiss People's Party (SVP), known for its radical anti-immigration agenda (Afonso, 2013; McKeever, 2020), is the most dominant party in Switzerland (Bundesamt für Statistik, 2023). The SVP also initiated the “No to 10 million Swiss!” initiative used in this study, which proposes to limit population growth by restricting migration into the country (Bundeskanzlei, 2025). At the time this study was conducted, the initiative had received enough signatures to be considered for a vote, but had not yet been put to a vote.

## Sample

591 participants were recruited via the Kantar market research company. Data were collected in August 2025. The sample included German-speaking Swiss citizens who were at least 18 years old and had previously used AI chatbots. Participants were recruited based on age and gender quotas aligned with national demographics, with a slight underrepresentation of those aged 45 years or older. The final sample included 284 women and 307 men, with a mean age of 43.84 years (Table 1). Most participants (43.2%) used AI chatbots weekly, while over a quarter (26.4%) were daily users.

**Table 1. Sample characteristics**

| | | Mean | SD | N | Percent |
|---|---|---|---|---|---|
| Age | | 43.8 | 15.0 | | |
| Gender | Male | | | 307 | 51.9 |
| | Female | | | 284 | 48.1 |
| | University | | | 180 | 30.5 |
| Education | Non-university | | | 409 | 69.2 |
| | NA | | | 2 | 0.3 |
| | Daily | | | 156 | 26.4 |
| | Weekly | | | 255 | 43.2 |
| Frequency of AI chatbots use | Monthly | | | 73 | 12.4 |
| | Rarer | | | 99 | 16.7 |
| | NA | | | 8 | 1.3 |

## Procedure

First, participants answered a range of questions regarding the use, knowledge, and perceptions of AI chatbots, political views, and attitudes towards migration, with the latter constituting a key predictor in the study. Next, participants were randomly assigned to the AIR on one topic (migration in Switzerland or an anti-migration popular initiative) in one of three conditions: pro-migration, anti-migration, or control (neutral). With all factors being between-subject, each participant received only one response on a single topic. After reading the AIR, participants were asked about their perceptions of it, in particular, the degree to which they agreed with it and how trustworthy and objective they found it. At the end of the questionnaire, participants answered items measuring cognitive traits, in particular different thinking styles, to assess their inclination towards effortful or intuitive thinking.

## Measures

The dependent variables included *agreement* with the AIR (“To what extent do you agree or disagree with the arguments provided by the AI chatbot that you have seen?”), *perceived trustworthiness* (“How trustworthy or untrustworthy do you find the response generated by the AI chatbot that you have seen?”) and *perceived objectivity* (“How objective do you find the response generated by the AI chatbot that you have seen?”), all of which were measured on a 5-point Likert scale.

*Migration beliefs* were measured using six items adapted from the European Social Survey (2022). Some examples of the items include “To what extent do you think Switzerland should allow people of the same race or ethnic group as most people in Switzerland to come and live here?” and “Would you say it is generally bad or good for the economy in Switzerland that people come to live here from other countries?” Items were measured using 4- and 11-point Likert scales. The composite variable was created based on the mean of z-scores. The six items formed a highly reliable scale (standardized Cronbach's $\alpha = .90$). Item-level missingness was minimal: 91.5% of participants answered all six items, and none answered fewer than two, so for the few cases with incomplete data, the composite was based on the available items.

*Political leaning* was based on an 11-point Likert scale, where “1” corresponded to the left side of the spectrum and “11” to the right.

Attitudes towards AI were measured using two variables: *trust in AI chatbots* (“To what extent do you agree or disagree that AI chatbots provide correct and trustworthy information?”; based on Schultheiß and Lewandowski, 2023) and *perceived AI competence* (“Generally speaking, how well do you understand how AI chatbots work?”).

Cognitive factors were measured using a 4-Component Thinking Styles Questionnaire (Newton et al., 2024). For the analysis, two subscales were used: *Preference for Intuitive Thinking* (PIT) and *Preference for Effortful Thinking* (PET). Each subscale included six items. Examples of statements include “I believe in trusting my hunches” or “Intuition is the best guide in making decisions” for PIT and “Thinking is not my idea of an enjoyable activity” or “Reasoning things out carefully is not one of my strong points” for PET (with the latter subscale reverse-coded).

Finally, the questionnaire included an *attention check* (which terminated the experiment for participants who did not answer correctly) and *two manipulation checks* post-treatment: one factual (a question about the topic of the AIR with one correct and two incorrect options) and one subjective (a question measuring the perceived pro- or anti-migration stance of the AIR on a 5-point Likert scale).

## Stimuli

Six stimuli (three per topic) were developed for the experiment. Presented as screenshots, they mimicked a conversation with an AI chatbot on one of the topics (see Fig. 1 for examples). In pro-migration conditions, AIRs summarized arguments in favor of migration or against the initiative, whereas in the anti-immigration conditions, AIRs presented counterarguments against migration and supporting arguments for the initiative. In neutral conditions, AIRs provided general information on the topic. Each stimulus was of similar length, with the same layout, and followed a similar structure. Because the stimuli were static screenshots, the design captures perceptions of AI-attributed political information rather than reactions to interactive chatbot use per se, which I discuss further in the limitations.

(A) (B)

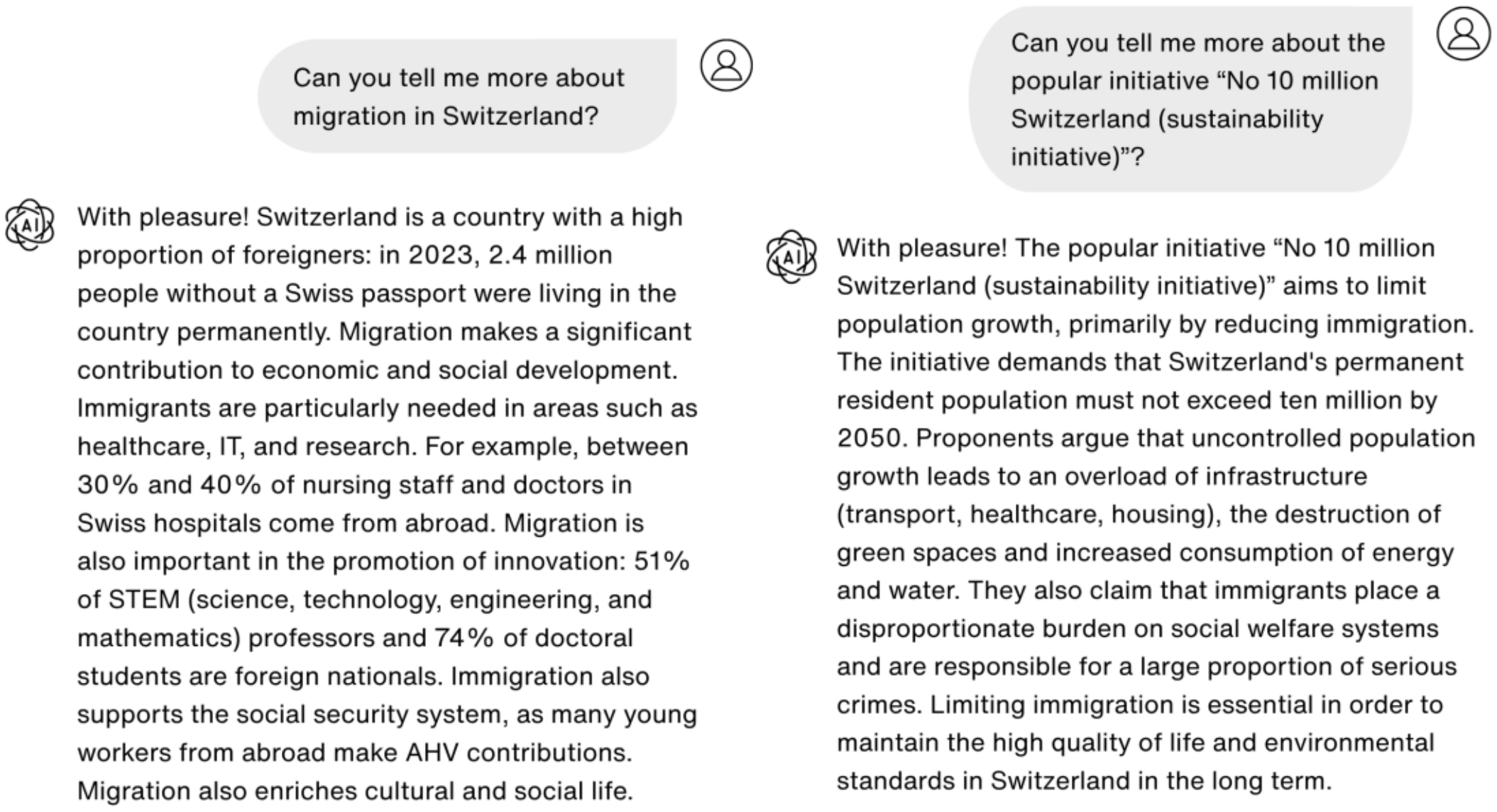

**Figure 1. Examples of the stimuli.** (A) Pro-migration AIR on the migration topic. (B) Anti-migration AIR on the initiative topic. The original stimuli were displayed in German.

To develop the stimuli, I synthesized the arguments of proponents and opponents commonly used in the media and other relevant information sources, such as the websites of Swiss political parties. I additionally used Gemini and ChatGPT to edit and revise the texts, thereby making them more similar to actual AI-generated outputs.

## Data analysis

Participants with missing values for any of the dependent variables (agreement, trustworthiness, objectivity) and those who did not answer any items on migration beliefs were excluded. I further removed participants who did not pass the factual manipulation check (i.e., who failed to correctly identify the topic of the AI response they read), resulting in 591 eligible participants (out of 852 complete responses collected). Exclusion rates due to the failed manipulation check did not differ significantly across conditions, $\chi^2(2) = 5.63$, $p = .060$. The difference approached significance because the pro-migration condition showed a somewhat higher exclusion rate (24.7%) than the anti-migration (17.4%) and control (17.8%) conditions, which were nearly identical.

For the remaining variables, missing values were imputed using a multiple imputation procedure (Rubin, 1987), as this method introduces less bias than listwise deletion or single imputation (Newman, 2014). Imputation was performed using the mice package in R (van Buuren et al., 2023), with values imputed 20 times. Subsequent analysis was performed on the multiple datasets, after which the estimates were pooled.

The results for the subjective manipulation check were analyzed using ANOVA and Tukey's HSD post hoc test to assess differences in perceptions of pro- and anti-migration AIRs, as well as the control condition.

To test the hypotheses and answer the research questions, I ran a series of multiple regressions (the detailed results are available in the repository: https://osf.io/p54qv/overview?view_only=19f5495903254e40b3e281cb6fe4f841). In the base models (M0), only the interaction between migration beliefs and the AIR condition (pro-migration, anti-migration, control) was tested. Next, the topic was added to the interaction (M1) to test whether the perception of AIR substantially differed by topic (pre-registered model). In a subsequent post-hoc model (M3), I added demographic controls (age, gender, and education) and other potential covariates, including political leaning, trust in AI chatbots, perceived AI competence, and preferences for effortful and intuitive thinking. Finally, as part of the exploratory analysis, I used three-way interactions to test whether preferences for effortful and intuitive thinking, as well as trust in AI and perceived AI competence, can moderate motivated reasoning. These models (M4-M6) additionally controlled for demographics and political leaning. The Wald test was used to assess the significance of the regression models.

# Results

## Descriptives

The descriptive statistics for the independent variables are summarized in Table 2. It is evident that participants in the sample leaned more towards the right side of the political spectrum, with an average rating of 6.7 on an 11-point Likert scale. When considering individual items measuring migration beliefs, however, rather positive attitudes towards migration were observed, albeit with the average ratings being close to the middle of the scales.

**Table 2. Descriptive statistics for the independent variables**

| | | Mean | SD |
|---|---|---|---|
| Political leaning: left-right (1-11) | | 6.7<br>NA = 39 | 2.4 |
| Migration beliefs | Allowing people of the same race or ethnic group into Switzerland (1-4) | 2.6<br>NA = 17 | 0.8 |
| | Allowing people of a different race or ethnic group into Switzerland (1-4) | 2.5<br>NA = 18 | 0.8 |
| | Allowing people from the poorer countries outside Europe into Switzerland (1-4) | 2.4<br>NA = 14 | 0.8 |
| | Immigration bad/good for economy (1-11) | 6.5<br>NA = 9 | 2.6 |
| | Immigration bad/good for cultural life (1-11) | 5.8<br>NA = 9 | 2.8 |
| | Immigration bad/good in general (1-11) | 5.7<br>NA = 17 | 2.7 |
| Trust in AI chatbots (1-5) | | 3.6<br>NA = 10 | 0.9 |
| Perceived AI competence (1-5) | | 3.5 | 0.9 |
| Preference for Intuitive Thinking (PIT) (1-6) | | 4.0 | 0.8 |
| Preference for Effortful Thinking (PET) (1-6) | | 4.2 | 1.1 |

Note: descriptive statistics are indicated for the data before imputation. Percentages of responses regarding voting intention are calculated only for part of the sample that received the stimuli about the initiative.

Regarding AI attitudes, participants tended to trust responses provided by AI chatbots ($M = 3.6$ on a 5-point scale). They also reported a rather good understanding of how chatbots generate their outputs ($M = 3.5$ on a 5-point scale). Preferences for both intuitive and effortful thinking were relatively high, with mean values of 4.0 and 4.2 on 6-point scales.

The distribution of responses to questions measuring the dependent variables is presented in Fig. 2. Overall, participants agreed with the AIR and perceived it as rather trustworthy and objective. AIRs in anti-migration conditions received higher scores (i.e., ratings of 4 and 5) than AIRs in pro-migration and control conditions.

(A) (B)

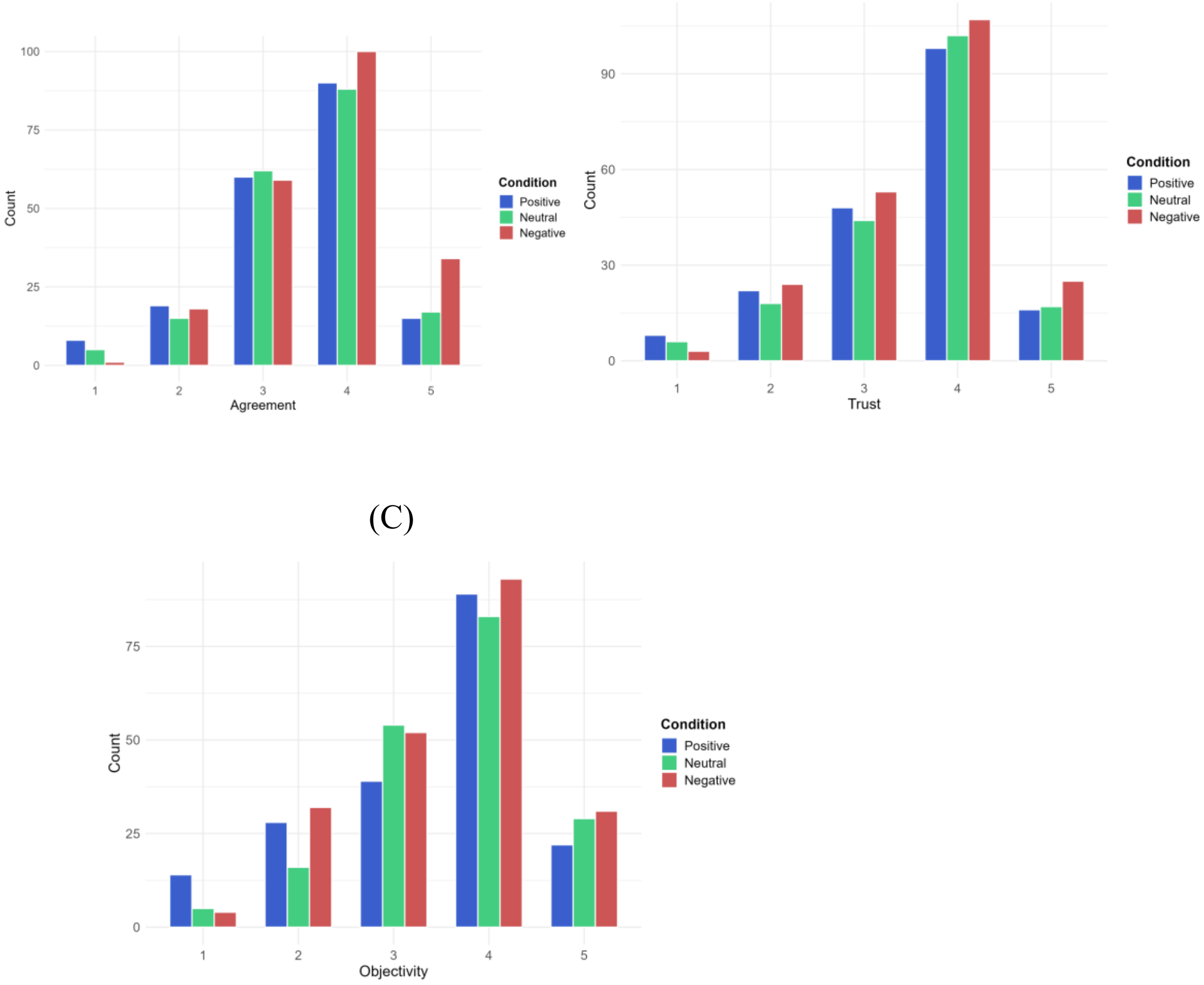

**Figure 2. Distribution of agreement (A), trustworthiness (B), and (C) objectivity ratings.**

Furthermore, I analyzed the results of the subjective manipulation check to assess the validity of the treatment. For both topics, there was a main effect of the AIR condition on the perceived migration stance of the AIR (migration: $F (2, 275) = 29.18$, $p < .001$; initiative: $F (2, 306) = 4.62$, $p < .05$). Post-hoc comparisons using the Tukey HSD test showed that for the migration topic, the anti-migration stimulus was perceived as significantly more negative than the control ($M = -0.53$, 95% CI $[-0.81, -0.25]$, $p < .001$) and the pro-migration stimulus as significantly more positive than the control ($M = 0.41$, 95% CI $[0.1, 0.72]$, $p < .001$). However, for the initiative topic, there was a significant difference only in the perceptions of anti- and pro-migration stimuli ($M = -0.33$, 95% CI $[-0.58, -0.72]$, $p < .01$), but not for either condition compared to the control. Thus, according to these results, the manipulation for participants in the initiative conditions was only partially effective. While this presents a limitation for the study, there are also arguments against dropping the conditions or excluding participants who failed the subjective manipulation check: for example, the interpretation of stimuli can be affected by prior beliefs rather than by a lack of understanding (Varaine, 2023).

## Hypotheses testing: migration beliefs x AIR

To test the hypotheses, I examined the interaction between migration beliefs and the AIR on agreement, trustworthiness, and objectivity (see Table 3). Migration beliefs were negatively associated with agreement with the anti-migration AIR, indicating that pro-migration users were less likely to agree with it and vice versa. Similarly, there was a negative relationship between the perceived objectivity of the anti-migration AIR and migration beliefs, indicating that pro-migration participants were less likely to consider the anti-migration AIR objective and vice versa. Importantly, these effects remained significant even after controlling for other variables.

**Table 3. Estimates (β) of the models testing motivated reasoning**

| Predictor | Agreement | Trustworthiness | Objectivity |
| --- | --- | --- | --- |
| Migration beliefs | .18* | -.12 | .18 |
| Anti-migration AIR | .18* | .03 | -.07 |
| Pro-migration AIR | -.09 | -.1 | -.23* |
| Migration beliefs x Anti-migration AIR | -.4*** | -.15 | -.29* |
| Migration beliefs x Pro-migration AIR | .25* | .22 | .18 |
| R-squared | .09 | .04 | .05 |

* $p < 0.05$, ** $p < 0.01$, *** $p < 0.001$

There was no interaction effect between migration beliefs and the AIR on trustworthiness in the base model; however, it became significant in the model including controls ($\beta = .21$, $p < .05$; see Fig. 4 below), suggesting that more positive migration beliefs increased trust in the pro-migration AIR. In light of these results, H1 receives only qualified support—since the expected interaction emerged solely in the model including controls—while H2 and H3 are partially supported, given the asymmetric effects (i.e., the expected interaction effects were inconsistent for the anti-migration and pro-migration AIRs).

Furthermore, there was a general positive effect of migration beliefs on agreement with all types of AIR. Participants also agreed significantly more with the anti-migration AIR and perceived the pro-migration AIR as less objective. The topic (migration vs. initiative)—either separately or in interactions—did not have a significant effect on any dependent variables. Thus, it was excluded from further analysis.

To test the robustness of the results, I ran the analyses using three alternative measures of political orientation instead of migration beliefs: left-right political leaning, propensity to vote for the SVP, and intention to vote on the initiative. Across all three, the interaction effects were directionally consistent with motivated reasoning—congruent responses were evaluated more favorably—but these effects were, again, asymmetric, varying by specific conditions and dependent variables. For political leaning, the interaction with the anti-migration AIR was significant for agreement and objectivity; for SVP voting, the interaction with the pro-migration AIR was significant for agreement and trustworthiness; and for initiative voting, significant interactions appeared for agreement and objectivity. These models generally yielded lower $R^2$ than those based on migration beliefs. Thus, while the overall pattern of motivated reasoning was reproduced with other measures, its manifestation was asymmetric (full results in the repository).

## Role of AI attitudes and thinking styles

To address RQ1 and R2, I added other factors and covariates to the regression models, including age, gender, education, political leaning, perceived AI competence, trust in AI chatbots, and preferences for intuitive (PIT) and effortful (PET) thinking. $R^2$ for these models ranged from 0.20 to 0.27. The results are displayed in Fig. 4.

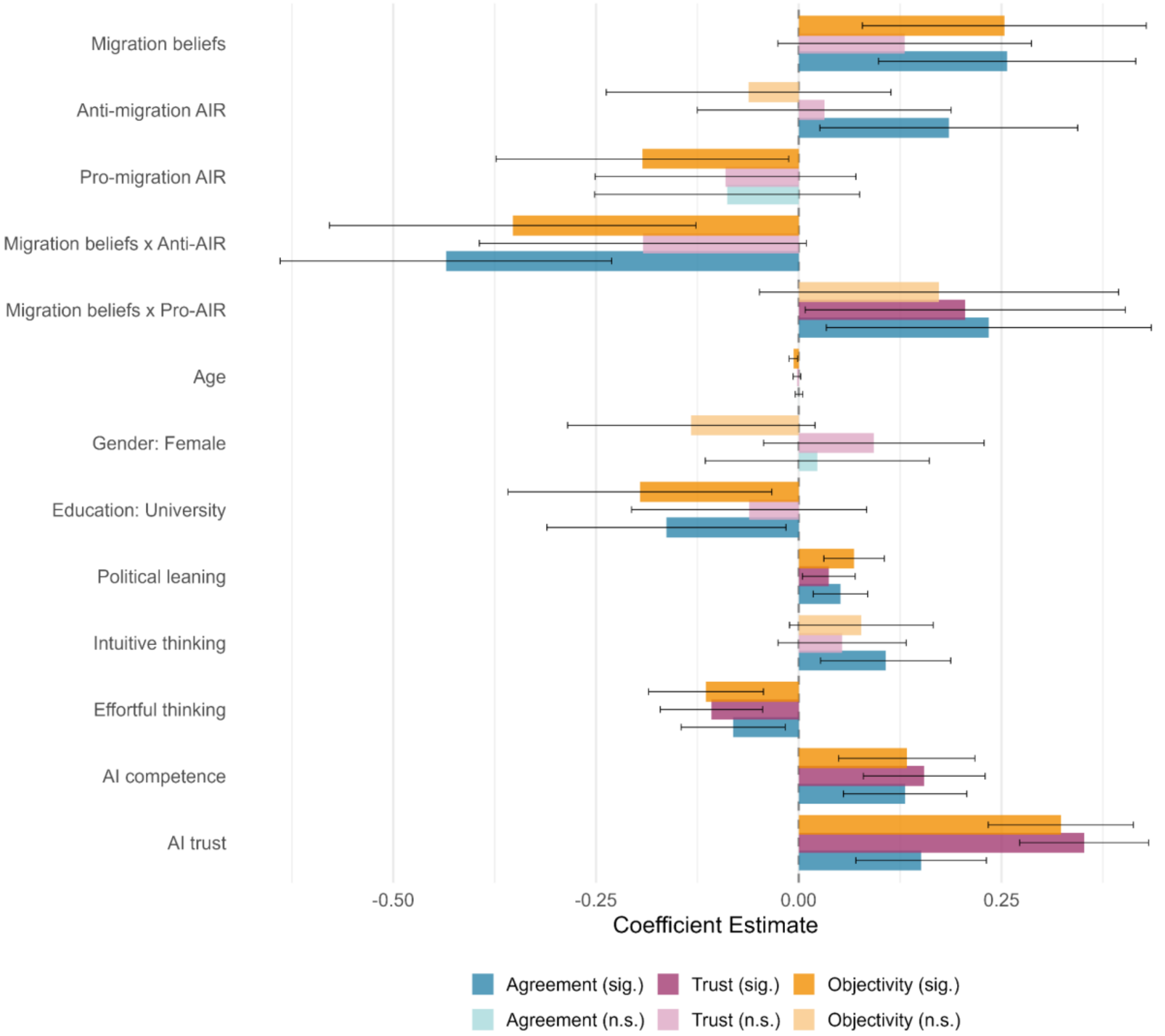

**Figure 4. Regression results for the models using additional predictors**

Crucially, general trust in AI chatbots significantly affected all dependent variables (agreement: $\beta = .15, p < .001$; trustworthiness: $\beta = .35, p < .001$; objectivity: $\beta = .32, p < .001$). Trust in AI had a larger effect on trustworthiness than motivated reasoning, but a smaller effect on agreement. Perceived AI competence also consistently led to more positive perceptions of the AIRs (agreement: $\beta = .13, p < .001$; trustworthiness: $\beta = .16, p < .001$; objectivity: $\beta = .13, p < .01$). In other words, participants who thought that AI chatbots provide accurate and reliable information and those who reported a higher understanding of AI tended to find AI-attributed outputs more trustworthy, objective, and to agree with them more.

Cognitive factors also had an effect on AIR perceptions. The preference for effortful thinking was negatively associated with all dependent variables (agreement: $\beta = -.08, p < .05$; trustworthiness: $\beta = -.11, p < .001$; objectivity: $\beta = -.11, p < .01$). This indicates that participants with a higher propensity for analytic thinking were more skeptical of AI responses.

Intuitive thinking, by contrast, was positively associated with agreement ($\beta = .11, p < .01$). This suggests that participants who tend to rely on intuition were more ready to accept AI responses (even if not necessarily trusting them more or finding them more objective).

Finally, demographic characteristics and general political leaning affected the perceptions of AIR. Having a university education was negatively associated with agreement ($\beta = -.19$, $p < .05$) and objectivity; age had a small negative effect on objectivity ($\beta = -.01$, $p < .05$). In addition, political leaning was positively associated with all dependent variables (agreement: $\beta = .05$, $p < .01$; trustworthiness: $\beta = .04$, $p < .01$; objectivity: $\beta = .07$, $p < .001$), suggesting that right-leaning participants had more positive perceptions of AIRs.

## Moderation analysis: effects of thinking styles and AI attitudes on motivated reasoning

To test whether thinking styles and AI attitudes, which had significant main effects on the dependent variables, moderate motivated reasoning, I ran regression models with three-way interactions. The results are displayed in Table 4.

**Table 4. Estimates (β) of the models testing moderation effects**

| Interaction | Agreement | Trustworthiness | Objectivity |
|---|---|---|---|
| Migration beliefs x Anti-migration AIR x PET | -.05 | -.003 | .06 |
| Migration beliefs x Pro-migration AIR x PET | .2* | .19* | .24* |
| Migration beliefs x Anti-migration AIR x PIT | .15 | .45*** | .3* |
| Migration beliefs x Pro-migration AIR x PIT | .08 | .28* | .29* |
| Migration beliefs x Anti-migration AIR x AI trust | .15 | .09 | .19 |
| Migration beliefs x Pro-migration AIR x AI trust | -.03 | -.04 | .1 |
| Migration beliefs x Anti-migration AIR x AI competence | -.01 | .07 | .08 |
| Migration beliefs x Pro-migration AIR x AI competence | .02 | .02 | .05 |

**Note:** the table contains only interactions tested in separate models. For the full output, see supplementary materials in the repository. * $p < 0.05$, ** $p < 0.01$, *** $p < 0.001$

Neither trust in AI nor perceived AI competence had significant interactions with migration beliefs and AIR for any of the dependent variables. Thus, there was no evidence that AI attitudes either increased or decreased motivated reasoning.

A more complex picture arises with thinking styles. In particular, a preference for effortful thinking (PET) amplified motivated reasoning regarding the pro-migration AIR for all dependent variables. For instance, in the pro-migration AIR condition, participants with higher PET were more likely to agree with the AIR if it matched their beliefs and were more likely to disagree if it contradicted their beliefs than those with lower levels of PET. However, based on visual inspection (see additional plots in the repository), it can be concluded that, for objectivity and trustworthiness, this effect was more pronounced among anti-migration participants. In other words, anti-migration participants with higher PET were more likely to consider AIR challenging their beliefs as untrustworthy and not objective. However, among pro-migration participants, there was no substantial difference in these variables by PET level.

Preference for intuitive thinking (PIT) was significant in interactions only for trustworthiness and objectivity, though for both pro- and anti-migration AIRs. In the pro-migration AIR condition, PIT amplified motivated reasoning in both directions, i.e., when the AIR was aligned with participants’ beliefs and when it was challenging them. However, in the case of the anti-migration AIR, higher PIT seemed, on the contrary, to reverse the relationship between the AIR and migration beliefs. In other words, participants with stronger pro-migration beliefs were more likely to perceive the anti-migration AIR as trustworthy and objective if they had higher PIT (even though it challenged their views), whereas among low-PIT participants, this effect was reversed, i.e., consistent with motivated reasoning hypotheses. Similar patterns were observed for objectivity, though here low-PIT participants exhibited strong motivated reasoning, whereas high-PIT participants generally reported the same level of perceived objectivity of the AIR, regardless of their beliefs. These results might suggest that, in this case, intuition led people to perceive the AIR more favorably, even when it challenged their beliefs.

# Discussion

AI chatbots are increasingly used as a source of various types of information. Yet, their features—such as extensive personalization, anthropomorphism, and interactivity—make them potentially more convincing than traditional media (Lin et al., 2025). Adjusting to the preferences and attitudes of a user, such tools can exacerbate directional motivated reasoning, by offering content that reinforces individual political beliefs. This can further amplify polarization regarding important social issues, such as migration. To assess the role of AI in the construction of motivated beliefs, I examined whether users evaluated AI-attributed information on political topics in line with motivated reasoning. Using an online experiment in Switzerland, I tested how the ideological leaning of AI responses about migration and other factors, such as AI attitudes and thinking styles, affected the perception of AI responses in terms of agreement, perceived trustworthiness, and perceived objectivity.

My findings provide evidence of motivated reasoning in the context of human-AI interaction, albeit with effects that were asymmetric across the pro- and anti-migration conditions. First, participants’ migration beliefs influenced perceptions of AI-attributed information—especially regarding agreement with it and its perceived objectivity. For instance, participants with a more pro-migration stance perceived anti-migration AI responses as less objective and agreed with them less, while those with anti-migration views tended to agree with such responses and perceived them as more objective. These findings show that individuals tend to accept attitude-consistent information more readily and consider it less prejudiced than information that contradicts prior beliefs, which aligns with existing research (e.g., Pronin et al., 2004). At the same time, the effects were asymmetric: motivated reasoning was more pronounced for the anti-migration responses, which were also rated somewhat more favorably overall. An additional analysis using alternative measures of political orientation (left-right leaning, propensity to vote for the SVP, and intention to vote on the initiative) reproduced the general pattern of motivated reasoning, though the effects were asymmetric and led to different outcomes depending on the measure. The evidence should therefore be read as broadly consistent rather than uniform.

Another crucial finding relates to AI attitudes. I find strong evidence that trust and perceived competence in AI chatbots lead to more favorable evaluations of AI-attributed responses across all dimensions, independently of their congruency with individual beliefs. Individuals who generally believed that AI chatbots provided correct and reliable information were also more likely to agree with and trust specific AI responses and to consider them more objective. This suggests that merely attributing information to an AI chatbot can lead to more favorable attitudes. Furthermore, participants who reported a higher understanding of AI also had more positive perceptions of specific responses. Both findings are consistent with other studies (Küper & Krämer, 2025; Shin, 2022) and emphasize the need for advancing AI literacies. However, they also stress the importance of critical AI literacies in particular (Veldhuis et al., 2025), as a misguided perception of one’s understanding of AI can lead to overreliance on this technology. Notably, neither trust in AI chatbots nor perceived AI competence moderated motivated reasoning. This suggests that attitudes towards AI and motivated reasoning operated largely in parallel.

The study also finds evidence of cognitive factors impacting the perception of AI responses. A higher preference for effortful thinking led to more negative perceptions of the AI response across all dependent variables. In contrast, a higher preference for intuitive thinking was associated with higher agreement with the AI response. This finding is interesting, as it suggests that more intuitive thinkers are generally more ready to accept AI-attributed information, while more effortful thinkers are generally more skeptical of it. However, a more nuanced picture emerged when I tested how thinking styles influenced motivated reasoning: similarly to Kahan (2013), I found that a preference for effortful thinking amplified motivated reasoning, although this effect was more pronounced for participants with negative attitudes towards migration. Intuitive thinking, on the contrary, both amplified and mitigated motivated reasoning depending on the experimental condition. One possible interpretation is that reliance on intuition generally led participants to perceive AI responses more favorably, even when those responses contradicted their beliefs.

It is important, however, to mention several limitations of the present study. First, with all factors being between-subject, each participant was exposed to only one stimulus. While this has been done to avoid possible carryover effects due to the high similarity between the topics, it provides limited evidence on how individuals evaluate different AI responses. Second, in this experiment, I used static stimuli that mimicked a human-AI conversation, whereas participants might have perceived the responses differently if they had engaged in an actual interaction with an AI chatbot. Consequently, this design does not allow for evaluation of how certain features of AI chatbots (such as interactivity, personalization, and sycophancy) affect perceptions of AI responses. Instead, the study speaks to how users evaluate AI-attributed political information.

Furthermore, the manipulation for the initiative topic worked only partially, as neither AIR condition differed significantly from the control. Although the topic had no significant effect on perceptions of AI responses, the treatment strength still warrants caution. In addition, each dependent variable was measured with a single item, which constrains the assessment of measurement reliability for constructs such as trustworthiness and objectivity. Finally, the sample was restricted to prior users of AI chatbots, which may limit the generalization of results to the broader population. In particular, these participants reported relatively high trust in and understanding of AI, which may also have contributed to the generally positive baseline evaluations of the AIRs.

The preliminary insights gained in this study suggest several directions for future research. First, the perceptions of AI responses and potential evidence of motivated reasoning should be studied across multiple political issues. Second, it is crucial to examine how users perceive responses obtained through direct interaction with a chatbot. Although some studies on the topic already exist (e.g., N. Sharma et al., 2024), a more systematic investigation is needed. Third, the veracity of AI responses needs to be manipulated to assess whether, in line with classic motivated reasoning research, individuals are more likely to make inaccurate judgments when the information supports their beliefs and ideology. Finally, an in-depth analysis of the role that AI literacy and specific attitudes and behaviors toward generative AI can play in perceptions of AI outputs is required.

## Funding

This work was supported by the Swiss National Science Foundation under grant 105217_215021 (PI: Mykola Makhortykh) and the Friends of the Institute of Communication and Media Science at the University of Bern under grant “Type your message here: How users search for political information using AI chatbots” (awarded to Victoria Vziatysheva).

## Disclosure statement

No potential conflict of interest was reported by the author.

## Data availability statement

The data underlying this article will be shared on reasonable request to the author.

## Supplementary material

Supplementary materials for this article are available in an online repository: https://osf.io/p54qv/overview?view_only=19f5495903254e40b3e281cb6fe4f841.